\documentclass{webofc}

\usepackage[varg]{txfonts}   
\usepackage{hyperref}
\usepackage{url}

\usepackage{graphicx}
\usepackage{bm}
\usepackage{amssymb}
\usepackage{mathrsfs}

\newcommand{\be}{\begin{equation}}
\newcommand{\ee}{\end{equation}}
\newcommand{\bea}{\begin{eqnarray}}
\newcommand{\eea}{\end{eqnarray}}
\newcommand{\lan}{\langle}
\newcommand{\ran}{\rangle}

\newcommand{\bn}{{\bar{\nu}}}

\newcommand{\nue}{\nu_e}
\newcommand{\num}{\nu_\mu}
\newcommand{\nut}{\nu_\tau}

\newcommand{\ga}{\gamma}
\newcommand{\GA}{\Gamma}

\hypersetup{colorlinks=true,citecolor=blue,urlcolor=blue,linkcolor=blue}
\begin{document}
\title{From Nuclear Double Charge Exchange Reactions to Lepton Number Violating Electron Scattering 	}

\author{\firstname{Horst} \lastname{Lenske\inst{1,2}}\fnsep\thanks{\email{horst.lenske@physik.uni-giessen.de}}
}

\institute{
Institut f\"ur Theoretische Physik, Justus-Liebig-Universit\"{a}t Giessen (Germany),
\and
NUMEN Collaboration, LNS Catania (Italy)
          }

\abstract{As an independent probe for weak interactions causing Lepton Number Violations lepton double charge exchange (LDCE) reactions at accelerators are proposed, apparently and surprisingly never considered before. Theoretical concepts are discussed, merging into a second order approach incorporating beyond-the-standard model (BSM) physics by utilizing the Left-Right Symmetric Model. As a first application, total cross sections of $\Delta L=-2$ ($e^-,e^+$) reactions on nuclear targets are estimated for beam energies up to several 100 GeV. Investigations of the largely unexplored rank-2 nuclear isotensor spectroscopy inherent to nuclear Double Beta Decay (DBD) with peripheral heavy ion double charge exchange (DCE) reactions are mentioned briefly. 
}
\maketitle
\section{Introduction}\label{sec:intro}
\begin{figure}
	\centering
	\includegraphics[width=0.45\linewidth]{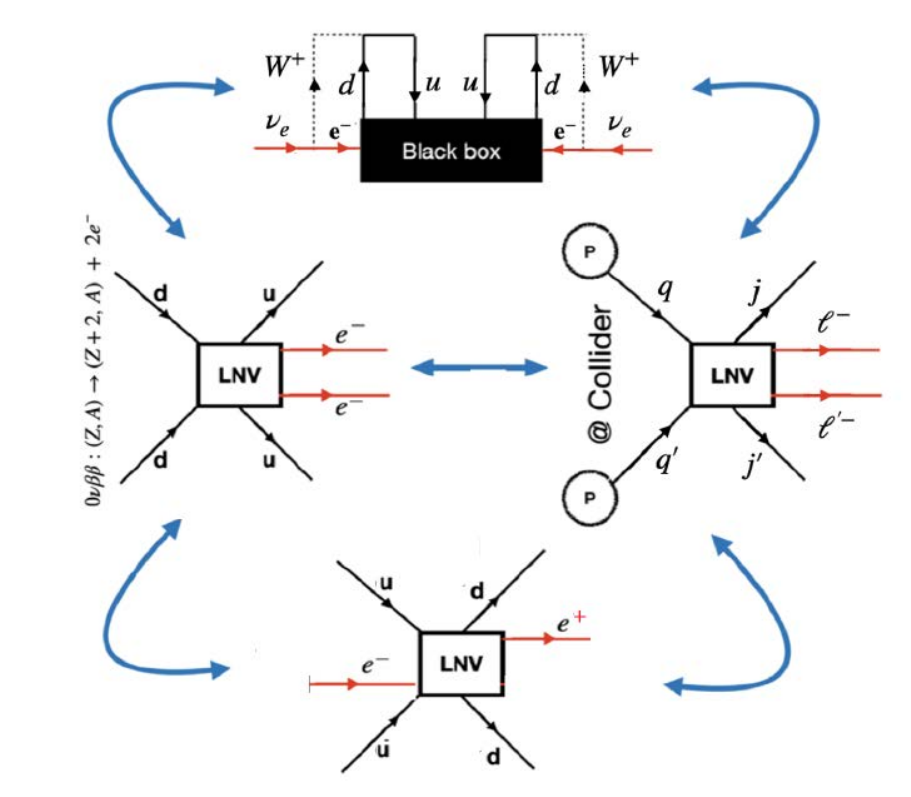}
	\caption{Pictorial illustration of the Black Box theorem \cite{Schechter:1982dbd,Babu:2022ycv} and its application to three compliant physical processes, namely $0\nu\beta\beta$, $l^\pm l^\pm jj$, and LDCE.}
	\label{fig:BBT}
\end{figure}

Lepton number violation (LNV) is a promising candidate for physics beyond the standard model (BSM). Traditionally, the respective research activities are focused on two widely disparate regions, namely nuclear neutrinoless double beta-decay (DBD) and searches for the production of equal-charge lepton pairs plus hadronic di-jets ($\ell^2j^2$). DBD occurs at the nuclear energy scales of a few MeV \cite{GERDA:2023wbr,Weinberg:1979sa,Ejiri:2019ezh,Dolinski:2019nrj,Cirigliano:2017djv} while $\ell^2j^2$ production is expected at the TeV-energies of Large Hadron Collider (LHC) \cite{VizanGarcia:2024lqu} or the Future Circular Collider (FCC) \cite{Antusch:2022ceb}. Energetically, these two regions are vastly separated. An approach bridging that immense gap and allowing to gain insight in general on weak double charged current (DCC) interactions over a larger energy range is desired. For that aim, lepton double charge exchange (LDCE) reactions on nuclear targets at accelerator facilities are the perfect tool. As will be seen, the region of incident energies between about 10~GeV and up to 1~TeV are especially appealing. The so-called \textit{Black Box Theorem} of Schechter and Valle \cite{Schechter:1982dbd}, illustrated in Fig.\ref{fig:BBT}, states that if one kind of LNV event is observed than also any other conceivable LNV mechanism will exist. Thus, the versatile character of LDCE reactions may serve to shed new light on LNV by the chance of a first-time observation, possibly by exploiting the research potential of existing facilities. 

A caveat of nuclear LNV studies is that at the same time the largely unexplored nuclear and hadron rank-2 isotensor spectroscopy together with the completely unknown double charged current (DCC) dynamics have to be understood. It is unlikely that this can be achieved with the required precision simultaneously. Using nuclear reactions, these almost unknown and unexplored nuclear modes can be studies separately. The NUMEN project is devoted to that task, providing for the first time systematic investigations of isotensor response functions in both $\beta^+\beta^+$ and $\beta^-\beta^-$ direction by means of heavy ion DCE reactions \cite{NUMEN:2018nqx,Lenske:2024dsc,Lenske:2024mdc}. An update on the latest theoretical developments is found  elsewhere in these proceedings \cite{Garofalo:2026var}.

\section{LDCE Reactions in the Left-Right Symmetric Model}\label{sec:Theory}
\subsection{Aspects of the Left-Right Symmetric Model and Majorana Neutrinos}\label{sec:LRSM}
One of the indications on the incompleteness of the otherwise extremely successful Standard Model is the lack of a mechanism for giving masses to the neutrino flavor states $\{\nue,\num,\nut\}$. That neutrinos do carry mass, however, is proven experimentally by flavor oscillations. The left-right (LR) symmetric model (LRSM) provides such a mechanism known as the see-saw mechanism by treating left-handed (LH) and right-handed (RH) lepton currents on equal footing \cite{Altarelli:2003ph,Buchmuller:2004nz,Kayser:2008rd,Barry:2013xxa}. Eliminating the gauge bosons in favor of their nucleonic sources an effective low-energy LRSM charged current (CC) Lagrangian is obtained
\be\label{eq:Lcc}
\mathcal{L}_{CC}=G_F
\left(j_{\mu L}(J^\mu_L+\kappa J^\mu_R)+j_{\mu R}(\lambda J^\mu_R+\eta J^\mu_L)
\right),
\ee
with  $G_F$ the Fermi coupling constant. Lepton CC currents  $j_{\mu,L/R}=\bar{\ell}\ga_\mu (1\mp\gamma_5)\nu_{\ell,L/R}$ are coupled to nucleon isovector currents $J^\mu_{L/R}=J^\mu\mp J^\mu_5$, both projected to good helicity. The latter are composed of vector and rank-2 tensor operators, contained in $J^\mu$, and axial vector and pseudo-scalar operators, included in $J^\mu_5$, respectively.

BSM aspects are incorporated through the LR mixing coefficients $\eta,\kappa,\lambda$ which are induced interactions resulting from quark and gauge boson mixing at the electroweak symmetry breaking scale, see e.g. \cite{Doi:1982dn,Tomoda:1990rs,Altarelli:2003ph,Buchmuller:2004nz,Kayser:2008rd,Barry:2013xxa,Vergados:2012xy}. 

Neutrino $\nue \leftrightarrow \num$ oscillations are indicating neutrino masses but also mean that the flavor states are not mass eigenstates. Rather, the flavored $\nu$'s are superpositions of at least three Majorana mass eigenstate $n_i$, $i\ge 3$, described by the  transformations:
\bea\label{eq:PMNS}
|\nu_{eh}\ran= \sum_{i=1}^{N_M}U^{(h)}_{ei}|n_{ih}\ran \quad ; \quad
|\bar{\nu}_{eh}\ran = \sum_{i=1}^{N_M}V^{(h)}_{ei}|n_{ih}\ran ,
\eea 
where $U$ and $V$ are typically expressed in terms of Pontecorvo–Maki–Nakagawa–Sakata-(PMNS) \cite{Pontecorvo:1957qd,Maki:1960ut} unitary matrices. While for flavor oscillations $N_M=3$ light massive neutrinos are sufficient, mass generation requires an additional number of much heavier Majorana neutrinos. In practice, three additional right-handed Majorana neutrinos of masses close to the Grand Unification scale are chosen, resulting in $N_M =6$, albeit neither that number nor the masses are fixed by any fundamental law. By that choice $U$ and $V$ become 3-by-6-dimensional rectangular matrices, representing uncomfortable surjective mappings between flavour and mass eigenstates. As a remedy, occasionally sterile neutrinos are postulated, seemingly also of help in other fields of high energy particle physics, see e.g. \cite{Bhattacharya:2026qzt}. 

\begin{figure}
	\centering
   \includegraphics[width=0.75\linewidth]{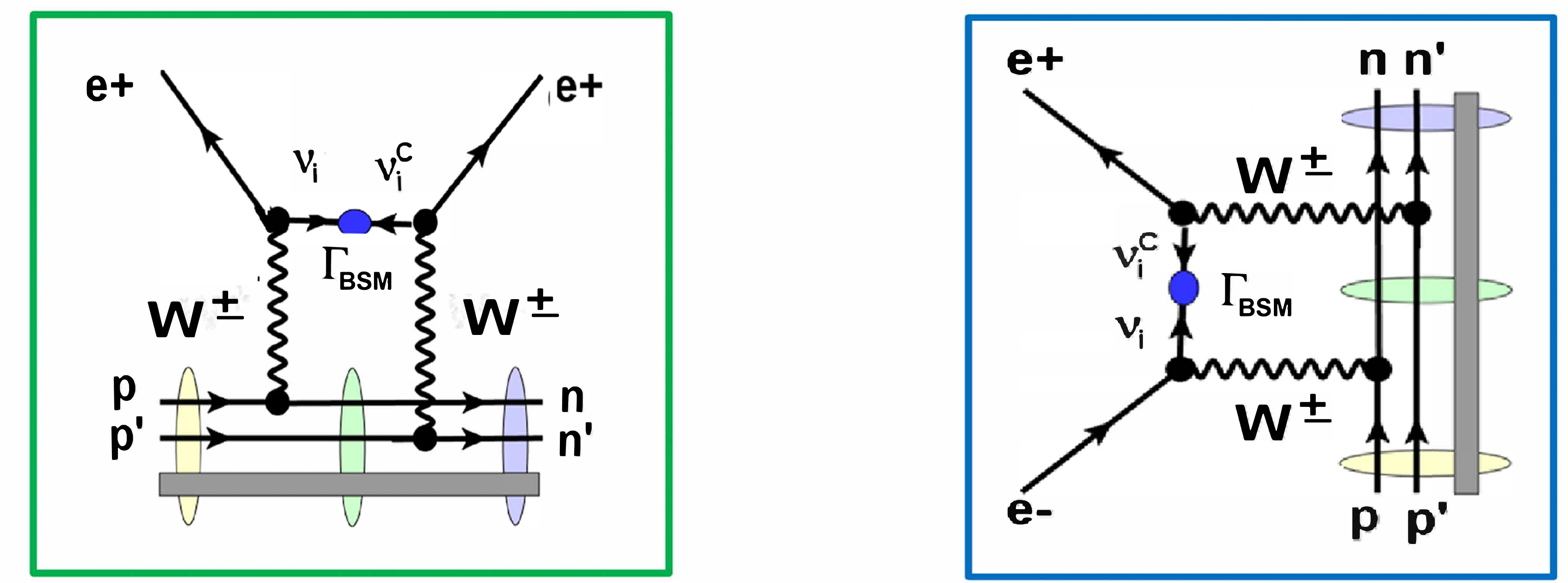}
	\caption{
    Feynman graphs of t-channel neutrinoless double beta decay (left) and of the s-channel LDCE reactions (right) for transitions $A\to B$ changing the hadronic charge by $\Delta Z=-2$. LNV is produced at a BSM-vertex $\Gamma_{BSM}$ acting on intermediate massive Majorana neutrinos $\nu_i \equiv \nu^C_i$. In practice, at energies well below the electro-weak symmetry breaking scale gauge boson exchange is replaced by contact interactions of strength $G_F$ - see Eq.\eqref{eq:Lcc}. }
	\label{fig:LDCE}
\end{figure}

\subsection{The LDCE Reaction Amplitude}\label{sec:Mee}
The LDCE reaction mechanism is depicted in Fig.\ref{fig:LDCE} and compared to DBD. A common feature of the two LNV-processes is their character of second order CC processes. That similarity is also apparent by a look to the reaction matrix element (RME) for a LDCE reactions $\alpha=e^-+ A(B_A,Z_A)\to e^+ + X_f(B_A,Z_A-2)=\beta$ invariant center-of-mass energy (squared) $s_\alpha=(p_e+p_A)^2$ is given by the 2$^{nd}$ order expression
\be \label{eq:RME}
\mathcal{M}^{(e^-e^+)}_{AX_f}(\mathbf{k}_\alpha,\mathbf{k}_\beta)=
\lan e^+,X_f,\mathbf{k}_\beta|\mathcal{L}_{CC}\mathcal{G}_\alpha\mathcal{L}_{CC}|\mathbf{k}_\alpha,A,e^-\ran
\ee
where $X_f(B_A,Z_A-2)$ is any hadronic state compatible with initial  baryon number $B_\alpha = B_A$ and total charge number $Z_\alpha=Z_A-1$. $\mathbf{k}_{\alpha,\beta}$ are the (invariant) three-momenta of relative motion in the in- and out-channels, respectively. While the total lepto-nuclear charge number $Z_\alpha=Z_\beta$ is conserved, the lepton number changes by two units, $L_\alpha=+1 \to L_\beta =-1$. Dissolving the pair of LRSM Lagrangians into their four helicity terms, denoted by the combined neutrino-nucleon helicity indices $h_i=\{h^{(i)}_\ell,h^{(i)}_N\}$, $h^{(i)}_{\ell,N}\in \{L,R\}$ Eq.\eqref{eq:RME} attains the form
\be 
\mathcal{M}^{(e^-e^+)}_{AX_f}(\mathbf{k}_\alpha,\mathbf{k}_\beta)
= \sum_{h_1,h_2}\GA_{h_1,h_2}\mathcal{M}^{(e^-h_1,e^+h_2)}_{AX_f}(\mathbf{k}_\beta,\mathbf{k}_\alpha),
\ee 
The strengths factors are $\GA_{h_1,h_2}\in\left[\{1,\eta_2,\kappa_2,\lambda_2\}\otimes \{1,\eta_1,\kappa_1,\lambda_1\}\right]$. Out of the in total 16 terms only the six terms linear in the BSM coefficients plus the leading L/L term of strength unity will give sizable contributions to the LDCE cross section. However, the evolution of the low-energy constants $\eta,\kappa,\lambda$ with energy is unknown.
 
Once the flavor neutrinos are generated they start to propagate as wave packets of the mass eigenstates where the initial configurations are defined by Eq.\eqref{eq:PMNS}.
Hence, the intermediate channels are given naturally by superpositions of $n_i + C_j$ configurations. The partial helicity-matrix elements become superpositions of half off-shell CC helicity amplitudes 
\be\label{eq:Meheh}
\mathcal{M}^{(e^-h_1,e^+ h_2)}_{AX_f}(\mathbf{k}_\beta,\mathbf{k}_\alpha)=
\int \frac{d^3k}{(2\pi)^3}
\mathcal{M}^{(e^+\bn_e, h_2)}_{X_fC}(\mathbf{k}_\beta,\mathbf{k})G^{(h_2h_1)}_{\bn_e\nue}(\mathbf{k})
\mathcal{M}^{(\nue h_1,e^-)}_{CA}(\mathbf{k},\mathbf{k}_\alpha)
\ee
with effective flavour neutrino propagators
\be 
G^{(h_2h_1)}_{\bn_e\nue}(\mathbf{k}) = \sum^{N_M}_{i=1}\sum_j\int dM_{C_j}\rho(M_{C_j})
V^{(h_2)}_{ej}G^{(h_2h_1)}_{m_iM_{C_j}}(\mathbf{k})U^{(h_1)\dag}_{ei},
\ee    
describing the s-channel propagation of the Majorana mass eigenstates and hadro-nuclear configurations $C_j$ which are constrained only by baryon  and charge number conservation \cite{Lenske:2026aap,Lenske:2026foj}. The propagators are defined by the Feynman propagators $S^{(i)}_F$ of the massive Majorana neutrinos $n_i$ and the many-body Green's function $G^{(A)}_{C_j}$ of the co-propagating hadro-nuclear systems $C_j$. Summation and integration over the spectral distribution $\rho(M_{C_j})$ of the set of hadro-nuclear states $C_j(B_\alpha,Z_\alpha)$ is performed. 

\subsection{LDCE Propagator and Helicity Mixing}\label{sec:LDCEProp}
Rather than  using closure and defining neutrino potentials as practiced in DBD, in LDCE theory the full structure of the intermediate system is retained. Hence, the in- and out-CC matrix elements are integrals over the space-like radial coordinates which in Eq.\eqref{eq:Meheh} led to the $k$-dependence of the integrand.  Performing the remaining integral over the time-like 4-momentum component of the intermediate system the result is
\be 
G^{(h_2h_1)}_{m_iM_{C_j}}(\mathbf{k}|w_\alpha)=
\int_{-\infty}^{+\infty}\frac{dk_0}{2i\pi}e^{-ik_0x_0}
\lan h_2|S^{(i)}_F(k_0,\mathbf{k})|h_1\ran G^{(A)}_{C_j}(w_\alpha-k_0,\mathbf{P}_\alpha-\mathbf{k})
\ee        
with $w_\alpha=\sqrt{s_\alpha}$ and total three-momentum $\mathbf{P}_\alpha=\mathbf{p}_e + \mathbf{p}_A$ which vanishes in the center-of-mass frame. Explicit results are found in \cite{Lenske:2026aap}. Of special interest are the helicity matrix elements of the Majorana neutrino Feynman propagators 
\be 
\lan h_2|S^{(i)}_F(k_0,\mathbf{k})|h_1\ran=\frac{1}{k^2-m^2_i}\left(\ga_\mu k^\mu (1- \delta_{h_1h_2})-m_i\delta_{h_1h_2}\right).
\ee
Hence, the mass terms are diagonal in helicity ($L_1L_2$ and $R_1R_2$ combinations of 1st and 2nd interaction lepton currents), but the four-vector terms are purely non-diagonal in helicity ($L_1R_2$ and $R_1L_2$ combinations of lepton currents). 
While DBD matrix elements are dominated by the mass term \cite{Tomoda:1990rs,Ejiri:2025oro}, the weights are reversed in high-energy s-channel LDCE reactions because the vector terms are enhanced kinematically with increasing incident energy. In this sense, LDCE and DBD are complementary tools, the one well suited for studying LNV through kinematical enhanced double charged current mechanisms, the other best suited for studying LNV by the static mass terms.  

The overall structure of the LDCE RME is given by a sum of a four-vector term $\mathcal{V}^\mu_{AX_f}$, containing the energy-momentum weighted LR-mixed terms, and a scalar amplitude $\mathcal{S}_{AX_f}$ which is determined by the Majorana masses $m_i$, both including PMNS-transformed propagator integrals. After appropriate reordering of integrations and summations one finds
\be 
\mathcal{M}^{(e^-h_1,e^+ h_2)}_{AX_f}(\mathbf{k}_\beta,\mathbf{k}_\alpha)=
\lan e^+ h_2|\ga_\mu\mathcal{V}^\mu_{AX_f}(\mathbf{k}_\beta,\mathbf{k}_\alpha)+\mathcal{S}_{AX_f}(\mathbf{k}_\beta,\mathbf{k}_\alpha)|h_1,e^-\ran
\ee

\subsection{LDCE Cross Sections}\label{sec:Xsec}
The unpolarized LDCE double differential cross section in the center-of-mass frame for inclusive reactions is
\be \label{eq:dsigma}
d^2\sigma^{(e^-e^+)}_{AX_f}(k_\alpha,\mathbf{k}_\beta)=S_A(M_{X_f})\Pi_{AX_f} \sum_{[s]}|\mathcal{M}^{(e^-e^+)}_{AX_f}(\mathbf{k}_\alpha,\mathbf{k}_\beta)|^2
dM_{X_f}d\hat{\mathbf{k}}_\beta,
\ee
where $\mathbf{k}_{\beta}$ are the invariant three-momenta in the $e^+ + X_f$ exit channels. $S_A(M_{X_f })$ is the spectral distribution of final states $X_f$. The summation over spin quantum numbers of initial and final states is denoted by $[s]$ and $\Pi_{A X}$ is a phase-space factor \cite{Lenske:2026aap}.

The total LDCE cross section accounting for the total yield of prompt $e^+$ at incident energy $T_{e^-}$ on a target nucleus $A$, leading to and integrated over the final hadro-nuclear configurations built on a nucleus $B(B_\alpha,Z_\alpha-1)$ of ground state mass $M_B$ is
\be 
\sigma^{(e^-e^+)}_{A}(T_{e^-})=
\int^{M_B+T_{e^-}}_{M_B}dM_X S_A(M_X)\overline{\sigma_{AX}(w_\alpha,M_X)}= 
\sigma^{(e^-e^+)}_{A,\mathcal{V}}(T_{e^-})+\sigma^{(e^-e^+)}_{A,\mathcal{S}}(T_{e^-})
\ee
where $\overline{\sigma_{AX}}$ is an angle-integrated reduced second order cross section. As a result one finds
an incoherent sum of the total cross sections from the vector and the scalar amplitude, respectively, which at high beam energies is dominated by orders of magnitude by $\sigma^{(e^-e^+)}_{A,\mathcal{V}}(T_{e^-})$. The results discussed below are representative for cross sections produced by the vector amplitude, $\sigma^{(e^-e^+)}_{A,\mathcal{V}}(T_{e^-})$. 

\begin{figure}
    \centering
    \includegraphics[width=0.65\linewidth]{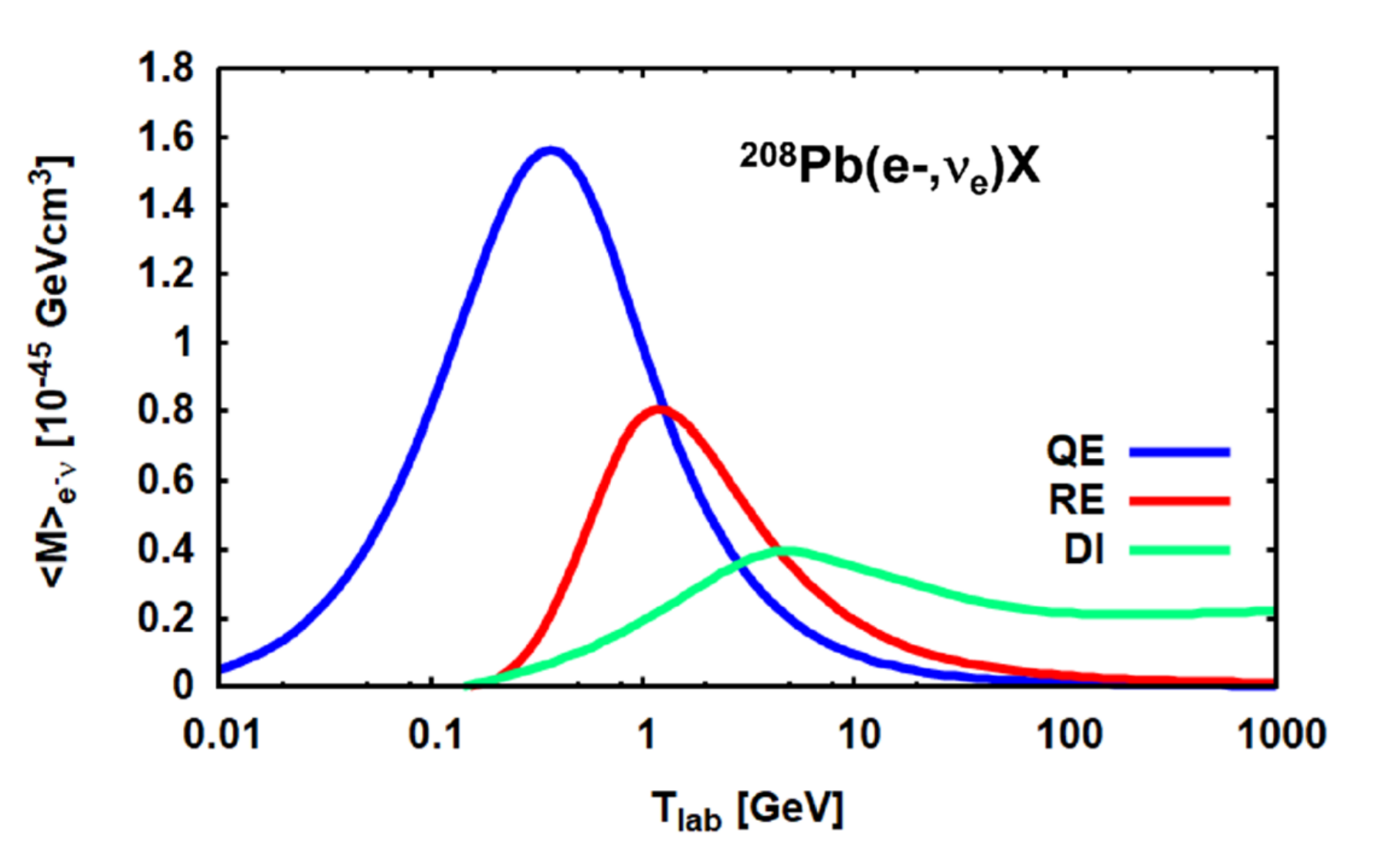}
    \caption{Charged-current mean matrix elements for $e^- +{}^{208}$Pb$\to \nue + {}^{208}$X for X=QE, RE, and DI.}
    \label{fig:MCC}
\end{figure}

\section{Numerical Studies}\label{sec:Examples}
In order to take full advantage of the large research potential of LDCE reactions studies over large incident energy ranges are to be performed, covering the unexplored LNV territory between the domains of nuclear structure and collisional energies. However, that attempt is confronted with the problem of a lack of theoretical methods suitable for the consistent description of first order CC and second order DCC lepton-nucleus reactions. Aa a way out of that dilemma a semi-microscopic approach is chosen which takes advantage of the wealth of data on $\nu_\mu \to \mu^-$ and $\bar{\nu}_\mu \to \mu^+$ reactions on nuclei \cite{Formaggio:2012cpf}. These data serve to extract mean CC-amplitudes which by the help of the event generator NUANCE \cite{Casper:2002sd} are decomposed into quasi-elastic (QE), resonance (RE), and deep-inelastic (DI) partial contributions. By \textit{lepton universality} the muon-data are used to derive corresponding CC matrix elements for electrons and positrons. In Fig.\ref{fig:MCC} the mean matrix elements for the CC reaction $e^- + {}^{208}$Pb$\to \nue + {}^{208}$X, X=QE, RE, and DI are shown. Corresponding results are obtained for the exit channel $\bn_e \to e^+$ reaction. A caveat of this way of modeling the LDCE-RME is that the calculated LDCE cross sections contain unavoidable and hard to control statistical and systematical uncertainties from the phenomenological CC-RME input. However, the obtained cross sections provide still important guidelines for estimating experimental yields.

Since the intermediate spectra are not observable, these matrix elements are well suited, at least for the present purposes of exploratory LDCE studies. Thus, using the mean CC-matrix elements as input for the in- and out CC-processes, Eq.\eqref{eq:Meheh} is evaluated numerically as function of nuclear mass number $A$ and incident energy $T_{e^-}=T_{lab}$.

\begin{figure}
    \centering
    \includegraphics[width=0.475\linewidth]{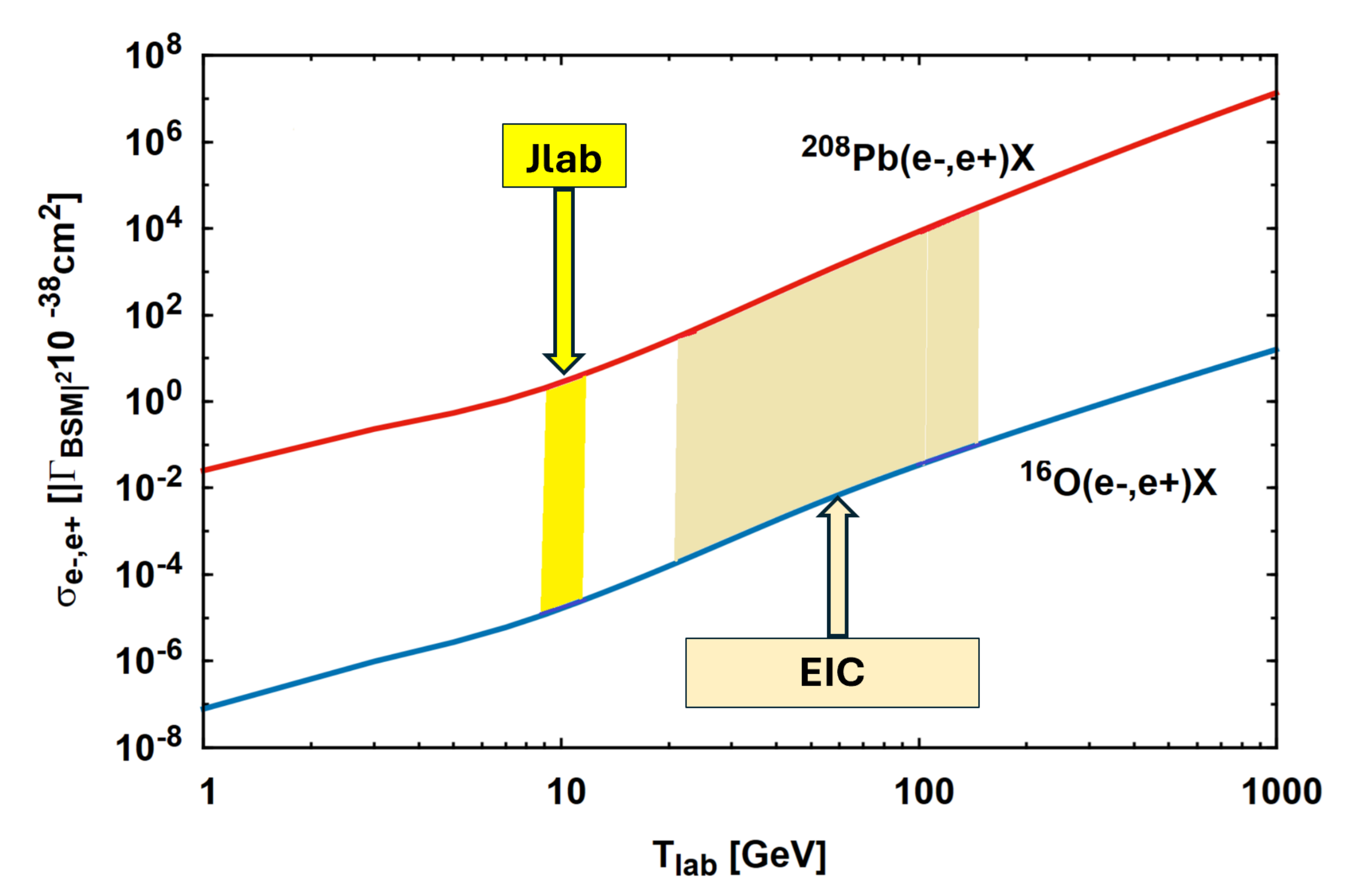}
    \includegraphics[width=0.475\linewidth]{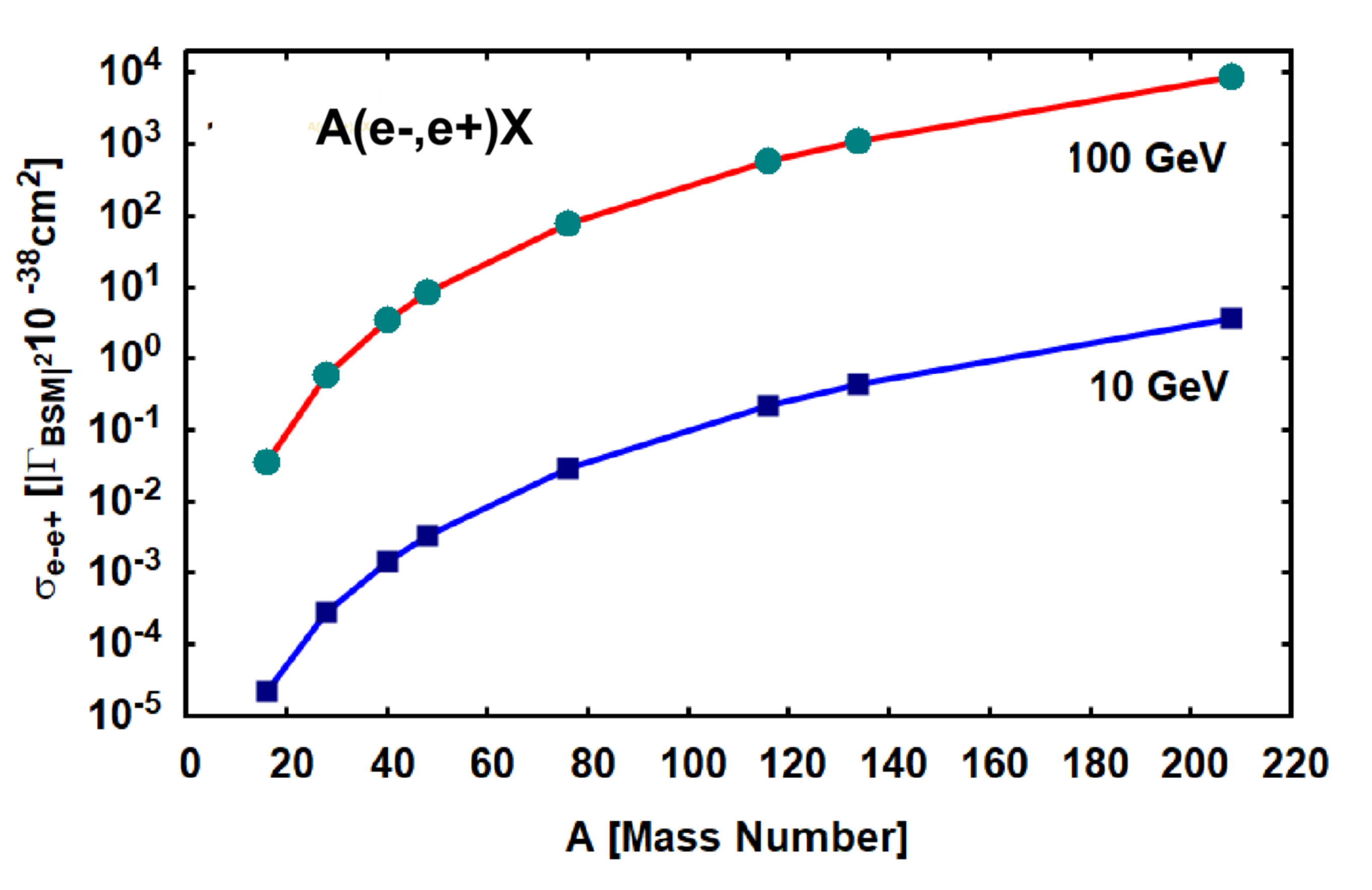}
    \caption{Left: Cross sections of  $(e^-,e^+)$ LDCE reactions on a $^{16}$O and a $^{208}$Pb target as a functions of the beam energy, representative for the L/R mixing four-vector components (see text). JLab and EIC energy regions are marked. Right: Mass dependence of the total LDCE cross section at $T_{lab}=10$~GeV and $T_{lab}=100$~GeV for a representative selection of nuclei, indicated by symbols, of potential experimental interest. The lines are drawn to guide the eye.}
    \label{fig:LDCE_EA}
\end{figure}

On the left of Fig.\ref{fig:LDCE_EA} reduced total LDCE cross sections on oxygen and lead nuclei are shown as function of the electron incident energy. The cross sections strongly increase with beam energy, reaching above $T_{lab}\simeq 10$~GeV strengths which might be large enough for observation. Note, however, that the cross sections are in units of the largely unknown BSM couplings $|\GA_{BSM}|^2$. Within the LRSM, $\GA_{BSM}\in \{\eta,\kappa,\lambda\}$ are estimated to be of order $10^{-7}\ldots 10^{-6}$ \cite{Dolinski:2019nrj}. Assuming from the 10~MeV region to the 10~GeV a moderate increase by a factor of 10, at JLab-energies total LDCE cross sections for prompt positron production of the order of $\sigma^{(JLab)}_{e^-e^+}\sim 10^{-48}cm^2$ could be expected optimistically. At EIC energies the yield will increase by about 6 to 8 order of magnitude, leading to $\sigma^{(EIC)}_{e^-e^+}\sim 10^{-40}cm^2$ as an upper limit. In \cite{Lenske:2026aap} more detailed estimates on experimental feasibilities are found. 

LDCE cross sections obviously increase strongly with the mass number of the target nucleus as indicated by the gap between the $^{16}$O and the $^{208}$Pb results in the left panel of Fig.\ref{fig:LDCE_EA}. Cross sections of mass number $16< A < 208$ are located within that gap. The main reason is that at the level of nucleons LDCE reactions are two-body processes, to which in the RE and DI regions also neutrons contribute. The dependence of LDCE cross sections on target mass number is illustrated in detail on the right in Fig.\ref{fig:LDCE_EA} for two incident energies of interest for JLab and the EIC experiments. The strong increase with mass number is convincingly visible. As functions of the energy LDCE cross sections increase like $T^3_{lab}$. The mass dependence evolves like a cubic or quartic function of $A$ while CC cross sections are linear in $A$. Thus, the mass dependence of LDCE cross section reflects the two-body structure of DCC interactions.   

\section{Discussion and Outlook}\label{sec:ConOut}
An important peculiarity encountered in LDCE reactions is that while in DBD the lepton number violation happens in t-channel exchange of massive Majorana neutrinos, in LDCE the latter are actively taking part in the reaction. Once they are generated in the s-channel process as part of the wave packet representing a flavor neutrino, they are co-propagating with the intermediate hadro-nuclear system and, as Majorana particles, are essential for LNV.  LDCE reactions allow direct manipulations of the kinematical conditions under which the massive $n_i$ neutrinos are, firstly, generated and, secondly, interact with the in- and out-going charged leptons and the nuclear constituents. LDCE reactions are of a more general character than DBD because they are not restricted to target material made of the known DBD-candidate nuclei. The target nuclei can be chosen freely which has the clear advantage that interactions  can be studied under variable nuclear structure conditions. If available, other lepton beams, notably muons, can be used. With electron beams LFV/LNV channels, e.g. $A(e^-,\mu\pm)X$,  will be accessible. Moreover, at higher energies, increasingly more details of LNV interactions will become accessible, e.g. contributions of higher-dimensional operators which under reaction theoretical aspect lead to first order amplitudes. 

\paragraph{Acknowledgments: }Inspiring discussion with Francesco Cappuzzello and Alessandro Spatafora especially - but not exclusively - on experimental issues have been of central importance. Financial support by DFG, grants Le439/16 and Le439/17, and INFN/LNS Catania is gratefully acknowledged.

%

%


\begin{thebibliography}{28}

\bibitem{GERDA:2023wbr}
M.~Agostini et~al. (GERDA, (GERDA Collaboration)*), {Final Results of GERDA on
  the Two-Neutrino Double-\ensuremath{\beta} Decay Half-Life of Ge76}, Phys.
  Rev. Lett. \textbf{131}, 142501 (2023), \texttt{2308.09795}.
  \doiwoc{10.1103/PhysRevLett.131.142501}

\bibitem{Weinberg:1979sa}
S.~Weinberg, {Baryon and Lepton Nonconserving Processes}, Phys. Rev. Lett.
  \textbf{43}, 1566 (1979). \doiwoc{10.1103/PhysRevLett.43.1566}

\bibitem{Ejiri:2019ezh}
H.~Ejiri, J.~Suhonen, K.~Zuber, {Neutrino-nuclear responses for
  astro-neutrinos, single beta decays and double beta decays}, Phys. Rept.
  \textbf{797}, 1 (2019). \doiwoc{10.1016/j.physrep.2018.12.001}

\bibitem{Dolinski:2019nrj}
M.J. Dolinski, A.W.P. Poon, W.~Rodejohann, {Neutrinoless Double-Beta Decay:
  Status and Prospects}, Ann. Rev. Nucl. Part. Sci. \textbf{69}, 219 (2019),
  \texttt{1902.04097}. \doiwoc{10.1146/annurev-nucl-101918-023407}

\bibitem{Cirigliano:2017djv}
V.~Cirigliano, W.~Dekens, J.~de~Vries, M.L. Graesser, E.~Mereghetti,
  {Neutrinoless double beta decay in chiral effective field theory: lepton
  number violation at dimension seven}, JHEP \textbf{12}, 082 (2017),
  \texttt{1708.09390}. \doiwoc{10.1007/JHEP12(2017)082}

\bibitem{VizanGarcia:2024lqu}
J.~Vizan~Garcia (ATLAS, CMS), {Heavy Neutrino Searches at LHC}, PoS
  \textbf{HQL2023}, 021 (2024). \doiwoc{10.22323/1.462.0021}

\bibitem{Antusch:2022ceb}
S.~Antusch, J.~Hajer, J.~Rosskopp, {Simulating lepton number violation induced
  by heavy neutrino-antineutrino oscillations at colliders}, JHEP \textbf{03},
  110 (2023), \texttt{2210.10738}. \doiwoc{10.1007/JHEP03(2023)110}

\bibitem{Schechter:1982dbd}
J.~Schechter, J.W.F. Valle, Neutrinoless double-$\ensuremath{\beta}$ decay in
  $\ensuremath{SU(2)\times U(1)}$ theories, Phys. Rev. D \textbf{25}, 2951
  (1982). \doiwoc{10.1103/PhysRevD.25.2951}

\bibitem{Babu:2022ycv}
K.S. Babu, R.K. Barman, D.~Gon\c{c}alves, A.~Ismail, {Probing lepton number
  violation and Majorana nature of neutrinos at the LHC}, JHEP \textbf{06}, 132
  (2024), \texttt{2212.08025}. \doiwoc{10.1007/JHEP06(2024)132}

\bibitem{NUMEN:2018nqx}
F.~Cappuzzello et~al. (NUMEN), {The NUMEN project: NUclear Matrix Elements for
  Neutrinoless double beta decay}, Eur. Phys. J. A \textbf{54}, 72 (2018),
  [Addendum: Eur.Phys.J.A 62, 151 (2026)], \texttt{1811.08693}.
  \doiwoc{10.1140/epja/i2018-12509-3}

\bibitem{Lenske:2024dsc}
H.~Lenske, J.~Bellone, M.~Colonna, D.~Gambacurta, J.A. Lay, {Induced Isotensor
  Interactions in Heavy-Ion Double-Charge-Exchange Reactions and the Role of
  Initial and Final State Interactions}, Universe \textbf{10}, 93 (2024).
  \doiwoc{10.20944/preprints202401.0458.v1}

\bibitem{Lenske:2024mdc}
H.~Lenske, J.~Bellone, M.~Colonna, D.~Gambacurta, {Theory of Majorana-Type
  Heavy Ion Double Charge Exchange Reactions by Pion\textendash{}Nucleon
  Isotensor Interactions}, Universe \textbf{10}, 202 (2024),
  \texttt{2405.13700}. \doiwoc{10.3390/universe10050202}

\bibitem{Garofalo:2026var}
C.~Garofalo, H.~Lenske, F.~Cappuzzello, M.~Cavallaro, Probing the intermediate
  propagators in majorana double charge exchange reactions, these proceedings
  (2026).

\bibitem{Altarelli:2003ph}
G.~Altarelli, K.~Winter, eds., {Neutrino mass}, Vol. 190 (Springer Tracts in
  Mod. Phys., 2003)

\bibitem{Buchmuller:2004nz}
W.~Buchmuller, P.~Di~Bari, M.~Plumacher, {Leptogenesis for pedestrians}, Annals
  Phys. \textbf{315}, 305 (2005), \texttt{hep-ph/0401240}.
  \doiwoc{10.1016/j.aop.2004.02.003}

\bibitem{Kayser:2008rd}
B.~Kayser, Neutrino mass, mixing, and flavor change (2008), \texttt{0804.1497}.
  \doiwoc{10.48550/arXiv.0804.1497}

\bibitem{Barry:2013xxa}
J.~Barry, W.~Rodejohann, {Lepton number and flavour violation in TeV-scale
  left-right symmetric theories with large left-right mixing}, JHEP
  \textbf{09}, 153 (2013), \texttt{1303.6324}. \doiwoc{10.1007/JHEP09(2013)153}

\bibitem{Doi:1982dn}
M.~Doi, T.~Kotani, H.~Nishiura, E.~Takasugi, {Double Beta Decay}, Prog. Theor.
  Phys. \textbf{69}, 602 (1983). \doiwoc{10.1143/PTP.69.602}

\bibitem{Tomoda:1990rs}
T.~Tomoda, {Double beta-decay}, Rept. Prog. Phys. \textbf{54}, 53 (1991).
  \doiwoc{doi:10.1088/0034-4885/54/1/002}

\bibitem{Vergados:2012xy}
J.D. Vergados, H.~Ejiri, F.~Simkovic, {Theory of Neutrinoless Double Beta
  Decay}, Rept. Prog. Phys. \textbf{75}, 106301 (2012), \texttt{1205.0649}.
  \doiwoc{10.1088/0034-4885/75/10/106301}

\bibitem{Pontecorvo:1957qd}
B.~Pontecorvo, {Inverse beta processes and nonconservation of lepton charge},
  Zh. Eksp. Teor. Fiz. \textbf{34}, 247 (1957).

\bibitem{Maki:1960ut}
Z.~Maki, M.~Nakagawa, Y.~Ohnuki, S.~Sakata, {A unified model for elementary
  particles}, Prog. Theor. Phys. \textbf{23}, 1174 (1960).
  \doiwoc{10.1143/PTP.23.1174}

\bibitem{Bhattacharya:2026qzt}
B.~Bhattacharya, A.~Datta, G.~Kumar, D.~Marfatia, {Axionlike particles and
  sterile neutrinos solve the
  B{\textrightarrow}K{\ensuremath{\nu}}{\ensuremath{\nu}}{\textasciimacron} and
  B{\textrightarrow}{\ensuremath{\pi}}K puzzles}, Phys. Rev. D \textbf{114},
  035046 (2026), \texttt{2605.24713}. \doiwoc{10.1103/gd5l-gjrz}

\bibitem{Lenske:2026aap}
H.~Lenske, F.~Cappuzzello, A.~Spatafora, {Lepton Double Charge Exchange
  Reactions as Probes for Lepton Number Violation},
  Phys. Rev. Lett. \textbf{137}, 242501 (2026).

\bibitem{Lenske:2026foj}
H.~Lenske, {Reaction studies of lepton number violation}, Nuovo Cim. C
  \textbf{49}, 115 (2026). \doiwoc{10.1393/ncc/i2026-26115-3}

\bibitem{Ejiri:2025oro}
H.~Ejiri, T.~Fukuyama, T.~Sato, {Right-handed weak currents in neutrinoless
  {\ensuremath{\beta}}{\ensuremath{\beta}} decays and ton-scale
  {\ensuremath{\beta}}{\ensuremath{\beta}} detectors}, Phys. Rev. C
  \textbf{111}, 065501 (2025), \texttt{2501.03454}. \doiwoc{10.1103/f4cf-vnr9}

\bibitem{Formaggio:2012cpf}
J.A. Formaggio, G.P. Zeller, {From eV to EeV: Neutrino Cross Sections Across
  Energy Scales}, Rev. Mod. Phys. \textbf{84}, 1307 (2012), \texttt{1305.7513}.
  \doiwoc{10.1103/RevModPhys.84.1307}

\bibitem{Casper:2002sd}
D.~Casper, {The Nuance neutrino physics simulation, and the future}, Nucl.
  Phys. B Proc. Suppl. \textbf{112}, 161 (2002), \texttt{hep-ph/0208030}.
  \doiwoc{10.1016/S0920-5632(02)01756-5}

\end{thebibliography}
\end{document}